\documentclass[journal]{IEEEtran}
\usepackage[T1]{fontenc}
\usepackage{cite}
\usepackage{amsmath,amssymb,amsfonts}
\usepackage{graphicx}
\usepackage[caption=false,font=footnotesize]{subfig}
\usepackage{textcomp}
\usepackage{url}
\usepackage{bm}

\begin{document}

\title{An ECG-based Biometric Authentication System using Deep Learning}
\author{Peter~Paul~Oketta\textsuperscript{1},
Michael~Ssengendo\textsuperscript{1},
Sudi~Murindanyi\textsuperscript{2},
Jan~Mikelson\textsuperscript{1},
and~Andrew~Katumba\textsuperscript{1}%
\thanks{\textsuperscript{1}Department of Electrical and Computer Engineering, Makerere University, Kampala, Uganda.}%
\thanks{\textsuperscript{2}Department of Computer Science, Makerere University, Kampala, Uganda.}%
\thanks{Corresponding author: Andrew Katumba (e-mail: andrew.katumba@mak.ac.ug).}}

\maketitle

\begin{abstract}
Biometric authentication systems are critical for safeguarding sensitive user data and securing access to various applications. However, traditional biometric modalities, such as fingerprints and facial recognition, which are widely used, are highly vulnerable to spoofing attacks because these traits can be easily replicated. The lack of robust liveness detection mechanisms in these systems further exacerbates the risk, potentially compromising data integrity and user privacy. Electrocardiogram (ECG) biometrics have emerged as a promising alternative, offering inherent liveness detection, resistance to spoofing, and satisfying key requirements like universality, collectability, uniqueness, and permanence. Despite previous research demonstrating the potential of ECG biometrics by achieving high accuracies on public datasets and data collected from wearables, a gap remains in practical, real-world deployment in everyday biometric scenarios.
This study bridges this gap by developing an end-to-end ECG-based biometric authentication system for mobile applications, leveraging a wearable ECG device and advanced deep learning techniques. Utilizing a Hierarchical Long Short-Term Memory (HLSTM) deep learning model trained on 3-minute ECG recordings from 60 individuals, our system achieved a high accuracy of 97\% on our training dataset. When evaluated on volunteer data, the system demonstrated a false acceptance rate (FAR) of 18\% and a false rejection rate (FRR) of 18\% for predictions made on a single segment for our best-performing threshold. To enhance reliability, we implemented a confidence system within our mobile application, which utilized a voting mechanism across multiple segments, resulting in an improved FRR of 4.167\% (1 in 24) and FAR of 6.667\% (1 in 15) during our real-world testing.
Our findings validate the feasibility and reliability of wearable ECG-based biometric authentication, accurately distinguishing genuine and imposter users. By bridging the gap between theoretical research and practical deployment, this work paves the way for adopting ECG biometrics as a secure and robust authentication solution, safeguarding user data, and mitigating the risks associated with traditional biometrics in various applications.
\end{abstract}


\maketitle

\section{Introduction}
\label{sec:introduction}
\IEEEPARstart{I}{n} today's digital landscape, where online interactions and transactions are ever-increasing, the necessity for robust and secure authentication systems has become critical\cite{aleidan2023biometric}. Our growing reliance on digital platforms to access services like social media, online banking, and many other applications has increased the risks associated with malicious activity and unauthorized access to sensitive information\cite{app11031125}. For many years, traditional identification methods, such as personal identification numbers (PINs) and passwords, have been the standard for securing access to digital systems\cite{10.1145/3410158}. However, these methods have significant vulnerabilities because PINs and passwords can easily be lost, forgotten, or stolen. They are also susceptible to various attacks, including phishing, brute force, and social engineering, that can severely compromise security\cite{8812730}.
Researchers have turned to more secure and user-friendly authentication methods to address these vulnerabilities. Biometric authentication has emerged as a promising solution to these challenges. Biometric authentication systems leverage unique human characteristics, such as fingerprints, facial features, and iris patterns, for identification. These methods offer improved security as they are inherently tied to the individual.
Among various biometric approaches, Electrocardiogram (ECG)-based authentication has emerged as an up-and-coming solution due to several advantages. Unlike external biometrics like fingerprints or facial features, ECG signals are internal physiological signals, making them extremely difficult to forge or replicate artificially\cite{6610486}. Physiological signals are measurable indicators of biological processes and functions within the human body. These signals include electroencephalogram (EEG) signals, which reflect brain activity, and ECG signals, which measure the electrical activity of the heart\cite{alduwaile2021using}.
ECG-based biometric authentication systems utilize the electrical activity from a person's heart for identification, leveraging the unique patterns that result from an individual's heart physiology and anatomy\cite{6610486}. Unlike traditional biometric methods, ECG offers liveness detection, ensuring that the data comes from a living individual, providing better security against spoofing attacks\cite{melzi2023ecg},\cite{6610486}. The difficulty in artificially replicating ECG signals makes them robust for secure authentication systems\cite{al2024person},\cite{mizgalewiczminimal}.
Recent advancements in deep learning have revolutionized ECG-based biometric systems. Convolutional Neural Networks (CNNs) have proven particularly effective in extracting spatial features from ECG signals\cite{s23020937}. Recurrent Neural Networks (RNNs) and Long Short-Term Memory (LSTM) networks have shown promise in capturing the temporal dynamics of ECG signals \cite{10421295}. Some researchers have successfully combined these architectures, creating CNN-LSTM models that leverage spatial and temporal features for improved accuracy\cite{obeidat2021hybrid}. These deep learning approaches have significantly outperformed traditional machine learning methods in terms of accuracy and robustness to noise, paving the way for more reliable ECG-based authentication systems.
While ECG-based biometric systems show promise, their widespread adoption faces several challenges. Current systems often struggle with signal variability caused by factors such as stress, physical activity, and medical conditions. For instance, heart rate variability during exercise or emotional stress can significantly alter ECG patterns, potentially leading to false rejections in authentication systems\cite{ZHOU2021106005}. Moreover, many existing studies rely on ECG data collected in controlled clinical environments using medical-grade equipment. While providing high-quality signals, this approach fails to account for the noise and variability present in real-world scenarios, particularly when using consumer-grade wearable devices\cite{9419924}.
In this work, we developed an end-to-end ECG-based biometric authentication system. We utilized the Nanoleq Oxa\footnote{\url{https://support.oxalife.com/hc/en-us}}, a wearable device that monitors signals such as ECG, heart rate, breathing rate, and heart rate variability. This allowed us to capture ECG signals in diverse, real-world conditions. To effectively handle the noise from the ECG signals while minimizing computational load, we implemented a simple preprocessing pipeline. The deep learning architecture we chose is designed to balance high accuracy and low computational complexity, allowing it to run on simple mobile devices with high inference speeds. The architecture incorporates attention mechanisms to focus on the most discriminative parts of the ECG signal, enhancing the reliability of our model.
ECG-based biometric systems have a wide range of potential applications. In healthcare, they could provide continuous patient identification, ensuring that medical records are always associated with the correct individual, even in unconscious or emergency situations \cite{10286620}. In cybersecurity, ECG biometrics could offer a highly secure method for accessing sensitive information or authorizing high-value transactions, potentially replacing or supplementing traditional two-factor authentication methods \cite{9123505}. Moreover, as Internet of Things (IoT) devices become increasingly prevalent, ECG-based authentication could enable seamless, secure access for smart home devices, vehicles, and wearable technology, enhancing security and user experience.
This paper presents a comprehensive approach to ECG-based biometric authentication that addresses some of the challenges facing current systems. By leveraging a consumer-grade wearable device, implementing simplistic preprocessing techniques, and developing a computationally efficient deep learning model, we aim to bridge the gap between theoretical studies and real-world applications. Our work advances biometric authentication and opens new possibilities for secure, user-friendly access control across various domains.
The remainder of this paper is organized as follows: Section \ref{sec:related work} reviews related work in biometric authentication based on ECG. In Section \ref{sec:research_gaps}, we identify key research gaps that form the basis of our study, leading to the specific contributions outlined in Section \ref{paper_contributions}. Our proposed methodology, including data acquisition, preprocessing techniques, and the deep learning model architecture, is detailed in Section \ref{methodology}. Experimental results are presented and analyzed in Section \ref{results}, followed by a discussion of their implications in Section \ref{discussions}. Finally, Section \ref{conclusion} summarizes our findings.
 
\section{Related Work} \label{sec:related work}
ECG-based biometric authentication systems have significantly evolved over the past few years, driven by the need for secure and reliable authentication methods. Initially, the focus was on fiducial point detection methods. These involved identifying key points on the ECG signal, such as the P, Q, R, S, and T waves, to extract biometric information\cite{9225361}. Although effective, these methods were often limited by their dependency on accurately detecting these points, which could be challenging in the presence of noise or variations in the signal. This dependency could lead to erroneous results if there were misdetections \cite{8768891}. Additionally, the feature extraction process was often complex and computationally intensive, limiting the practicality of fiducial point methods in real-time applications.
 
To address these limitations, researchers began exploring non-fiducial methods, which do not rely on detecting specific points in the ECG waveform. Instead, these methods focus on the ECG signal's overall morphology and statistical properties, making them more robust to noise and variations. Non-fiducial methods often involve advanced signal processing techniques to extract discriminative features from the ECG signal\cite{app11031125}. These approaches have shown promise in improving the accuracy and robustness of ECG-based biometric systems. By bypassing the need for fiducial point detection, they reduce complexity and improve the scalability of the system\cite{9691577}.
 
The growth of deep learning has further revolutionized ECG-based biometric authentication. Deep learning models, particularly convolutional neural networks (CNNs) and recurrent neural networks (RNNs), have demonstrated superior performance in automatically extracting and learning features from raw ECG signals. These models can capture complex patterns and temporal dependencies in the data, leading to significant improvements in the accuracy and robustness of these models. The fact that these approaches eliminate the need for manual feature extraction makes them more efficient and scalable for real-time biometric authentication applications\cite{ZHAO2018168}.
Several studies have built upon these advancements, showcasing diverse deep-learning architectures and techniques to further enhance the performance and scalability of ECG-based biometric systems, as listed below.

Aleidan et al.\cite{aleidan2023biometric} implemented a multi-phase approach that includes preprocessing the ECG signals to remove noise, transforming these signals into 2-D spectrogram images, and employing an ensemble deep learning technique. This technique combined the VGG16 pre-trained model and Long Short-Term Memory (LSTM) architectures for feature extraction. The final identification was performed using a LightGBM boosting classifier. Their methodology resulted in a highly accurate and robust biometric identification system, achieving an accuracy of 98.7\%, a precision of 98.01\%, a recall of 97.1\%, and an AUC of 0.98.
 
Similarly, Prakash et al. \cite{prakash2023deep} proposed a method that involves preprocessing ECG beats by denoising, detecting R-peaks, and segmenting the beats, which are then converted into grayscale images. These images are fed into a deep learning model featuring a Siamese network that automatically extracts features. A customized activation function was developed to ensure faster convergence of the deep learning network. The proposed system was tested using the publicly available ECGID biometric database, achieving an accuracy of 99.85\%, a sensitivity of 99.30\%, a specificity of 99.85\%, and a positive predictivity of 99.76\%.
 
In their study, Li et al. \cite{li2020toward} proposed a novel approach for ECG-based biometric identification utilizing a Cascaded Convolutional Neural Network (CNN) framework. The authors introduced two distinct CNN models: the Feature extraction CNN (F-CNN) and the Matching CNN (M-CNN). The F-CNN is designed to extract fine, representative features from ECG signals, which are then fed into the M-CNN for identity matching. This dual-CNN structure enhances the system's generalization capability, making it adaptable to varying data sizes without needing retraining when new data is added or removed.
 
Jyotishi et al.\cite{jyotishi2021ecg} proposed a method using a hierarchical long short-term memory (HLSTM) network with an attention mechanism. Their process involves preprocessing the ECG signal by filtering, normalizing, and segmenting it into overlapping windows without requiring fiducial point detection. The segmented ECG sequences are fed into the proposed HLSTM model, which captures temporal variations through two stacked LSTM layers. An attention layer is incorporated to assign higher weights to the ECG complexes containing more biometric information for each individual. Notably, the proposed model achieved impressive accuracy rates of 99.98\% and 99.96\% for person identification using the PTB and ECG-ID databases, respectively. For verification, the model attained an equal error rate (EER) of 0.28\% and 0.32\% for the PTB and ECG-ID databases, respectively.

Expanding on these advancements, recent research integrates wearable devices for ECG data collection, enhancing the practical application of biometric systems. Some of these studies are listed below.

Chun et al.\cite{inproceedings} investigated using ECG signals for user authentication in wearable devices. The study employed the Short Time Fourier Transform (STFT) to analyze ECG data, focusing on both magnitude and phase information for accurate identification. Data was collected using a Nymi band, a wearable ECG sensor developed by Nymi Inc. The sensor’s two electrodes make contact with a finger on one hand and the wrist on the other, enabling non-invasive ECG signal collection. This method was tested on 15 subjects using the wearable sensor and 89 subjects from a public ECG database, demonstrating low equal error rates (EER) of 0.9\% and 2.2\%, respectively.

Ramli et al.\cite{RAMLI2016305} focused on developing a portable ECG detection kit designed as a wearable
bracelet integrated with an Android application and a backend system for data processing. The system uses wavelet transform for feature extraction and Support Vector Machine for classification, achieving a promising Equal Error Rate (EER) of 2.0069\%. 

Pourbabaee et al.\cite{pourbabaee2018deep} collected ECG data from 33 women wearing OMsignal apparel during
daily activities. The data was processed to extract signature windows of 10 consecutive heartbeats, which were then fed into a deep convolutional neural network (CNN). The performance of the CNN was evaluated on validation and testing datasets. The results show high accuracy rates, with an overall accuracy of 95.25\% and 95.95\% for validation and testing, respectively.

Martinho et al.\cite{martinho2018towards} proposed a system using physiological signals integrated into a human-computer interaction setup. The wearable devices used include sensors for ECG (on the forearms and chest) and BVP (on the index finger). Feature extraction focused on waveform
morphology, and classifiers like k-Nearest Neighbors and Naive-Bayes were used for identification and authentication tests. The results indicated that BVP did not significantly improve performance, but using windows of different lengths for ECG signals enhanced performance. Key results showed Rank-1 Error of Identification (EID) values of approximately 2\% and 8\% for within and across-session identification tests and Equal Error Rate (EER) values of 4\% and 13\% for authentication tests.

The research from Repcik et al.\cite{repcik2020biometric} involved three approaches to feature extraction: time-domain feature extraction,
wavelet-domain feature extraction, and a deep learning approach using a 1D convolutional
neural network. The study, conducted with 29 participants, employed a wristband from Maxim
Integrated for data collection. This device facilitated non-invasive ECG signal recording under various conditions. Results indicated that the deep learning method was particularly effective, demonstrating a high accuracy rate of 98.7\%, with minimal false acceptance (3.7\%) and false rejection rates (1.3\%).

Lehmann et al.\cite{lehmann2020heartbeats} conducted a seven-day field study with 20 participants wearing a chest-belt ECG tracker. Data processing included downsampling, filtering, segmentation, and feature computation. Results indicated a best Equal Error Rate (EER) of 9.15\% for identification based on 15 heartbeats while utilizing an SVM classifier.

Nawawi et al.\cite{nawawi2024biometric} conducted a study that involved 22 participants wearing Hexoskin Proshirts
and HeartIn Fit shirts. ECG data was preprocessed and analyzed using 29 machine-learning classifiers. The Quadratic SVM classifier achieved the highest accuracy at 96.8\%. Further improvement of this classifier increased accuracy to 97.4\%, with a sensitivity of 97.4\% and a precision of 97.7\%.

\section{Research Gaps} \label{sec:research_gaps}
Our review of current research in ECG-based biometric authentication has identified several key gaps that this paper aims to address:

Many studies focus primarily on developing deep learning models that achieve high accuracies. However, there is a noticeable lack of attention to implementing and deploying these systems in real-world scenarios. This gap between theoretical advancements and practical applications hinders the adoption of ECG-based authentication in everyday use cases.

Much of the current research utilizes ECG data collected using medical-grade ECG acquisition devices. While these datasets offer high-quality signals, they fail to represent the variability and noise present in real-world environments. This limitation reduces the generalizability of developed models to practical applications where ECG signals are collected using consumer-grade devices in diverse settings.

 While some studies have begun to use wearable devices for ECG data collection, many have not progressed beyond this stage in developing practical applications. This gap in research leaves the potential for creating user-friendly, mobile-ready authentication systems based on ECG data from wearable devices unexplored.
 
 Despite the emergence of deep learning as a state-of-the-art approach in biometrics and other fields, many studies using wearable ECG devices continue to rely on conventional machine learning algorithms. This represents a missed opportunity to leverage deep learning's capabilities in handling the complex characteristics of ECG signals from wearable devices.
 \section{Paper Contributions} \label{paper_contributions}
The primary contributions of our work are as follows: 
\begin{enumerate}
    \item We curated a novel ECG dataset from data collected using a commercially available wearable device, which was used for both training and validating our model. 
    \item We designed a new model architecture, specifically an LSTM with an attention mechanism, effectively capturing temporal dependencies and important features in the data.
    \item We developed a robust evaluation strategy involving three distinct datasets. Initially, we trained on a dataset with short ECG recordings and evaluated on one with longer recordings. Subsequently, we reversed this approach by training on longer recordings and testing on the dataset with shorter recordings. Finally, we merged both datasets to increase sample diversity and evaluated the model on newly collected data.
    \item To validate real-world performance, we successfully deployed the model on a mobile platform integrated into a Flutter app, enabling practical, real-world testing.
\end{enumerate}

\section{Proposed Methodology} \label{methodology}
\begin{figure*}[htbp]
    \centering
     \includegraphics[width=0.7\textwidth]{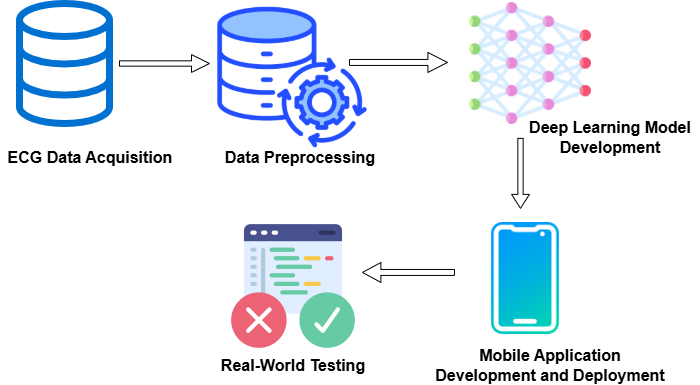}
    \caption{Methodology Workflow for ECG-Based Biometric Identification System}
    \label{fig:methodology_workflow}
\end{figure*}

Our proposed method consists of five key components. First, our data acquisition process collects ECG signals from individuals wearing the Oxa wearable. This approach, using data from consumer-grade devices rather than online datasets, most of which are collected using medical equipment, ensures our dataset reflects real-world ECG data quality. Second, we apply preprocessing to clean and standardize the raw ECG signals, preparing them for our model development. Third, we develop a deep learning model that can perform biometric identification and verification, leveraging an architecture capable of capturing the unique characteristics of individual ECG patterns. Fourth, we deploy this model in a mobile application, bridging the gap between theoretical performance and practical usability. Finally, we conduct real-world testing to validate the system's performance. 
\subsection{Data Acquisition}
\subsubsection{Training Datasets}
The training data for this study was acquired from Nanoleq AG\footnote{Nanoleq AG [Online]. Available: \url{https://www.nanoleq.com/}.}. The training data comprised two distinct datasets, Dataset A and Dataset B. \\
\textbf{Dataset A} contained ECG recordings from 49 individuals, with approximately 3 minutes of data per person. \\
\textbf{Dataset B} consisted of much longer ECG recordings from 14 individuals, with over 10 hours of data per person. \\Notably, three individuals were present in both Dataset A and Dataset B. All data from Nanoleq AG was collected using their proprietary Oxa device.

\subsubsection{Collected Dataset}
A separate dataset of 7-minute recordings was collected from 35 individuals to evaluate the proposed biometric authentication system. This data was also acquired using the Oxa wearable device.
\begin{table}[h]
\caption{\textbf{Summary of Datasets Used}}
\label{tab:datasets}
\setlength{\tabcolsep}{2pt} 
\begin{tabular}{|p{60pt}|p{80pt}|p{80pt}|}
\hline
\textbf{Data Split} & \textbf{Number of Individuals} & \textbf{Recording Duration} \\
\hline
Dataset A & 49 & $\sim$3 minutes per person \\
Dataset B & 14 & $\sim$10 hours per person \\
\hline
Collected Dataset & 35 & $\sim$7 minutes per person \\
\hline
\end{tabular}
\end{table}

Informed consent was obtained from all participants before data collection, according to ethical guidelines.

\subsection{Data Preprocessing}
The ECG signals undergo three main preprocessing steps to prepare them for model training and evaluation. These include filtering, segmentation, and amplitude normalization, which are crucial for enhancing signal quality and facilitating effective feature extraction.
\begin{figure*}[htbp]
    \centering
    \includegraphics[width=\textwidth]{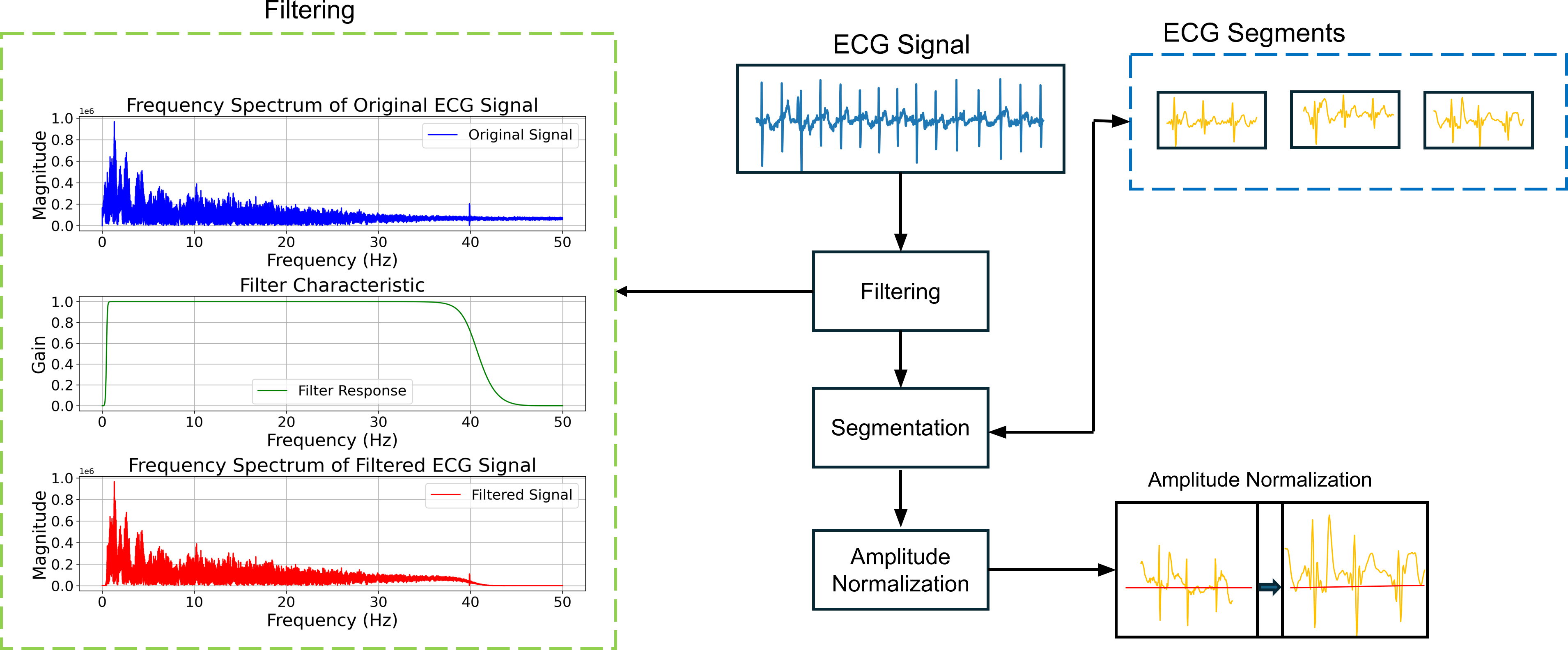}
    \caption{Graphical representation of the pre-processing operations performed on ECG signals. The filtered ECG signal is segmented into 2-second segments and then normalized using z-score normalization.}
    \label{fig:preprocessing_steps}
\end{figure*}

\begin{figure*}[!t]
    \centering
    \includegraphics[width=\linewidth]{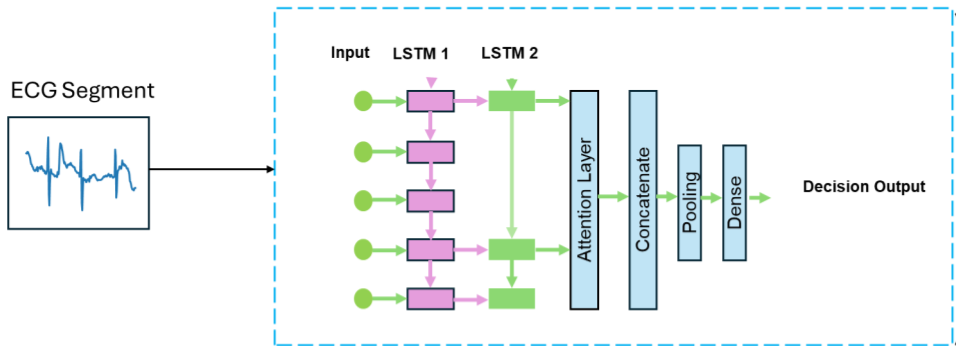}
\caption{ Architecture of the Hierarchical Long Short-Term Memory (HLSTM) network with an attention mechanism. This model
processes sequential ECG data through two stacked LSTM layers and applies an attention mechanism to assign importance scores,
merges outputs from the LSTM and attention layers and utilizes a global average pooling layer followed by a dense softmax
layer for classification.}
    \label{fig:model_architecture}
\end{figure*}

\subsubsection{Filtering}
A bandpass filter of order 6 with a passband range of 0.5 Hz to 40 Hz was applied to the ECG signals to remove common artifacts such as baseline drift and movement artifacts. This filtering step is crucial in improving the signal quality. The passband covers most of the relevant signal information, including the high-frequency components of the QRS complex, ensuring that the ECG signals are effectively filtered while preserving important features.

\subsubsection{Blind Segmentation}
The segmentation technique used to create the training and testing datasets involved using a fixed window to produce fixed-length segments without explicit peak detection. This reduces the complexity of our preprocessing while also being computationally less demanding. We perform segmentation with a window of 2 seconds, corresponding to 200 samples, due to the 100Hz sampling rate of the Oxa device used for data collection. 

To create the training dataset, we employed a segmentation strategy with overlapping windows with an overlap of 0.75 to address two key challenges. First is data augmentation: we significantly increase the amount of training data by extracting training and testing segments using a sliding window. This augmented dataset allows the model to learn from a wider variety of ECG patterns, reducing the risk of overfitting to limited training data. Second is position invariance, where the overlap ensures each heartbeat appears in multiple segments but at different positions. This approach forces the model to become insensitive to the specific starting point of the ECG waveform within a segment. The training segments are selected from the initial portion of the signal, while testing segments are derived from the latter portion. This approach ensures that there is a separation between the training and testing data.

\subsubsection{Amplitude Normalization}
We used z-score normalization as the amplitude normalization technique.
This approach was selected due to its robustness against outliers and noise and its ability to standardize the data distribution, which is beneficial for many deep-learning models. Additionally, normalized data often leads to faster convergence and improved performance of deep learning models, as the models can focus on the underlying patterns rather than being influenced by varying amplitudes.

\subsection{Deep Learning Architecture}
\noindent The deep learning approach explored in this study was a \textbf{Hierarchical Long Short-Term Memory (HLSTM)} network enhanced with an attention mechanism inspired by \cite{jyotishi2021ecg}.

The HLSTM with Attention model architecture used is shown in Figure \ref{fig:model_architecture}. This model integrates two LSTM layers stacked on each other with an attention mechanism. The input layer takes in ECG segments of a certain length, followed by the two stacked LSTM layers to process sequential ECG data. The attention layer then assigns importance scores to different parts of the sequence, enhancing focus on the most relevant segments.

The concatenate layer merges outputs from the second LSTM and attention layers, combining temporal features with attention-weighted representations. A global average pooling layer then reduces this to a fixed-length vector. Finally, a dense softmax layer classifies the input, with the output shape determined by the number of individuals N in the training set.

The versatility of the HLSTM with Attention model allows it to be employed for both biometric identification and verification:

\textbf{Biometric Identification:} For the task of identifying an individual among many (one-against-many classification), the complete model architecture is utilized. The input ECG signal is processed through all the layers, including the dense softmax layer, to classify the individual.\\
\indent \textbf{Biometric Verification:} In verification scenarios where the goal is to confirm an individual's claimed identity (one-to-one comparison), the model functions as a feature extractor. Specifically, the outputs from the attention layer, referred to as context vectors, are used. These context vectors encapsulate the most relevant features of the ECG signal.

\subsection{Hyperparameter Optimization}

To determine the optimal parameters for our HLSTM model, we conducted a hyperparameter optimization study using Optuna,\footnote{Optuna [Online]. Available: \url{https://optuna.org/}.} a hyperparameter optimization framework. This approach allowed us to explore the hyperparameter space in a systematic way and find the configuration that yielded the best performance for our data.

The optimization process involved the following hyperparameters:

\begin{enumerate}
    \item LSTM units in the first and second layers
    \item Learning rate
    \item Batch size
    \item Optimizer
\end{enumerate}

We selected a subset of 30 individuals from Dataset A for this process. After applying our preprocessing steps, we performed a 70-30 train-validation split on this subset. We then used Optuna to perform a series of trials, each evaluating a different combination of hyperparameters. The objective was to maximize the model's validation accuracy. The study yielded the following optimal configuration after 50 trials, each testing a unique combination of LSTM units, learning rate, batch size, and optimizer over 100 epochs.

\begin{table}[h]
\centering
\caption{Optimal hyperparameters from Optuna study}
\begin{tabular}{|l|l|l|}
\hline
\textbf{Parameter} & \textbf{Test range} & \textbf{Best Value} \\
\hline
LSTM layer 1 units & 32-128 (step=32) & 96 \\
LSTM layer 2 units & 32-128 (step=32) & 128 \\
Learning rate & 1e-4 - 1e-2 (log scale) & 0.002774 \\
Batch size & 32-128 (step=32) & 64 \\
Optimizer & Adam, SGD, RMSprop & Adam \\
\hline
\end{tabular}
\label{tab:optuna_results}
\end{table}

These optimized hyperparameters were then used in the final HLSTM model architecture as shown in Table \ref{tab:model_architecture}.

\begin{table}[h]
    \centering
    \caption{HLSTM Architecture}
    \begin{tabular}{|p{5cm}|c|}
        \hline
        \textbf{Layer (type)} & \textbf{Output Shape} \\
        \hline
        input\_1 (InputLayer) & (None, 200, 1) \\
        \hline
        lstm (LSTM) & (None, 200, 96) \\
        \hline
        lstm\_1 (LSTM) & (None, 200, 128) \\
        \hline
        attention (Attention) & (None, 200, 128) \\
        \hline
        concatenate (Concatenate) & (None, 200, 256) \\
        \hline
        global\_average\_pooling1d (GlobalAveragePooling1D) & (None, 256) \\
        \hline
        dense (Dense) & (None, N) \\
        \hline
    \end{tabular}
    \label{tab:model_architecture}
\end{table}

\subsection{ECG Biometric Identification}
For ECG biometric identification, the HLSTM model was trained on various datasets. The preprocessing steps described earlier were applied to all datasets. The training splits are shown below in Table \ref{tab:data_train_test_splits}.

\begin{table}[h]
\caption{\textbf{Training and Testing Splits for ECG Datasets}}
\label{tab:data_train_test_splits}
\setlength{\tabcolsep}{3pt} 
\centering
\begin{tabular}{|p{50pt}|p{90pt}|p{90pt}|}
\hline
\textbf{Dataset} & \textbf{Training Segments} & \textbf{Testing Segments} \\ \hline
A & 11,631 (237 per person) & 4,753 (97 per person) \\ \hline
B & 67,158 (7,197 per person) & 33,558 (2,397 per person) \\ \hline
C (A+B) & 14,066 (237 per person) & 5,703 (97 per person) \\ \hline
\end{tabular}
\end{table}

\textbf{Training details for Individual Datasets}
\begin{enumerate}
    \item \textbf{Dataset A:} The first 2 minutes of ECG recordings were used for training, and the remaining 1 minute was used for testing.
    \item \textbf{Dataset B:} Training segments were extracted from the first hour, while test segments were obtained from the first 20 minutes after the third hour.
    \item \textbf{Dataset C (Merged A+B):} Due to the different lengths of the two datasets, all recordings were reduced to a 3-minute window. The first 2 minutes were used for training, and the remaining 1 minute was used for testing.
\end{enumerate}
All models were trained using the Adam optimizer with a learning rate of 0.002774 for 100 epochs. Categorical cross-entropy was employed as the loss function, and a batch size of 64 was chosen based on the results of the Optuna study.
\subsection{ECG Biometric Verification}

\begin{figure*}[!t]
    \centering
    \includegraphics[width=0.8\linewidth]{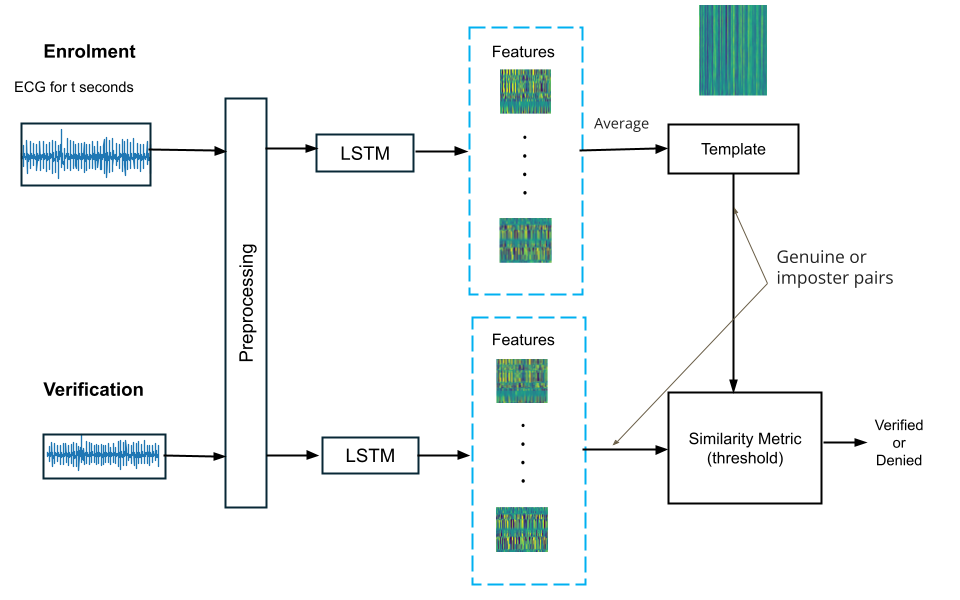}
\caption{Verification Pipeline. The pipeline consists of two main processes: enrolment and verification. During enrolment, the ECG signal is preprocessed, features are extracted using an LSTM model, and a template is created by averaging context vectors. During verification, a new ECG segment undergoes similar preprocessing and feature extraction, followed by template matching and classification using a similarity metric over a certain threshold to determine if the segment belongs to the enrolled user.}
    \label{fig:pipeline_for_new_data}
\end{figure*}

We defined two main processes, as shown in Figure \ref{fig:pipeline_for_new_data}, to use the model for data it was not trained on: enrolment and verification.

\paragraph{Enrolment Process}

\begin{enumerate}
    \item ECG signal preprocessing: The data is first processed following the preprocessing steps described earlier.
    \item Feature extraction: The HLSTM model extracts the relevant features from the preprocessed signal.
    \item Template creation:
    \begin{enumerate}
        \item The context vectors corresponding to all segments in the enrolment window are averaged.
        \item This average vector is the template, representing the enrolled subject's ECG identity.
    \end{enumerate}
\end{enumerate}

The ECG template is computed by averaging the context vectors obtained from segmented ECG data. Given a set of segmented ECG data \( \{ s_1, s_2, \ldots, s_k \} \) with \( k \) segments, the context vector \( c_i \) for each segment \( s_i \) is obtained. The template \( T \) is then computed as the mean of these context vectors.
\paragraph{Verification Process}
\begin{enumerate}
    \item Segment processing: A new unseen segment is preprocessed and then passed to the HLSTM model to generate a context vector.
    \item Template matching: A similarity or distance metric is calculated between the new segment's context vector and the ECG template for the user being verified.

    \item Classification: A threshold is applied to the similarity/distance metric. If the value is above the threshold, the segment is classified as belonging to the enrolled user (genuine). Otherwise, it's classified as an imposter.
\end{enumerate}\par

\subsubsection{Experiment to determine a better similarity/distance metric}
The effectiveness of the described approach hinges on accurately measuring the similarity between context vectors and templates. To identify the optimal metric for this task, we compared the performance of cosine similarity and Euclidean distance through an experiment.
The HLSTM model trained on dataset A was used to extract features and create context vectors for every segment of each person within dataset B. A template was created for each person from the features extracted by the model for the first 30 segments of the recording.
Pairs were then generated containing a context vector and its corresponding template, as well as pairs of a context vector and a template for another individual, all labeled 1 for the same and 0 for different. Each user was matched with a template from another user that was mismatched. The dataset contained 72,800 pairs, with 36,400 pairs for genuine matches and 36,400 pairs for imposter scenarios. 

\subsubsection{Generalizability of models}

To comprehensively assess the effectiveness of the different models in identifying new individuals, we evaluated the performance of models trained on datasets A, B, and C on our collected data through our pipeline. Each HLSTM model was used to extract features and create context vectors for each person's segment. A template was created for each person from the features extracted by the HLSTM for the first 30 2-second segments of the recording.
Pairs that contained a context vector and its corresponding template were generated, and a context vector and a template for another individual were labeled 1 for the same and 0 for different. Each user was matched with a mismatched template from the other users. Two hundred four genuine and imposter pairs were generated for each user, giving 7,140 pairs for genuine matches and 7,140 pairs to simulate imposter scenarios. Using the same similarity metric, models trained on datasets A, B, and C were all evaluated over different thresholds.\\

\subsubsection{Experiment for best Enrolment time}
Using our best-performing model and its best-performing threshold, we conducted experiments with different enrolment durations over which templates could be generated and still gave good results. Templates were generated from 4 to 180 seconds of ECG data, and the corresponding performance metrics were determined.

\section{Results} \label{results}

\subsection{ECG Biometric Identification}

The models achieved high results for biometric identification and significantly improved their performance when trained on longer recordings, i.e., Dataset B. This improvement suggests that the model benefits from extended training data, potentially due to its ability to capture a broader range of variations within ECG signals.

Table \ref{tab:hlstm_performance} compares the performance metrics of the three models.

\begin{table}[h]
\caption{\textbf{Performance of Different HLSTM Models}}
\label{tab:hlstm_performance}
\setlength{\tabcolsep}{3pt}
\centering
\begin{tabular}{|p{60pt}|p{40pt}|p{40pt}|p{40pt}|p{40pt}|}
\hline
\textbf{Training Dataset} & \textbf{Accuracy} & \textbf{Precision} & \textbf{Recall} & \textbf{F1 Score} \\
\hline
A & 0.95 & 0.95 & 0.95 & 0.94 \\
\hline
B & 0.98 & 0.98 & 0.98 & 0.98 \\
\hline
C & 0.97 & 0.96 & 0.97 & 0.97 \\
\hline
\end{tabular}
\end{table}

\subsection{ECG Biometric Verification}

\subsubsection{Selection of Similarity Metric}
The pipeline for unseen data involved selecting an appropriate distance or similarity metric to compare the features extracted from ECG signals for biometric verification. 

Table \ref{tab:euclidean_performance} presents the performance metrics obtained using Euclidean distance as the similarity metric for various threshold values.

\begin{table}[h]
\caption{\textbf{Performance Metrics with Euclidean Distance}}
\label{tab:euclidean_performance}
\setlength{\tabcolsep}{3pt} 
\renewcommand{\arraystretch}{1.5} 
\centering
\begin{tabular}{|p{40pt}|p{40pt}|p{40pt}|p{40pt}|p{40pt}|}
\hline
\textbf{Threshold} & \textbf{Accuracy} & \textbf{Precision} & \textbf{Recall} & \textbf{F1 Score} \\ \hline
60 & 0.52 & 0.97 & 0.08 & 0.15 \\
65 & 0.59 & 0.95 & 0.22 & 0.36 \\
70 & 0.67 & 0.92 & 0.39 & 0.55 \\
75 & 0.73 & 0.87 & 0.57 & 0.69 \\
80 & 0.80 & 0.82 & 0.78 & 0.80 \\
85 & 0.76 & 0.74 & 0.90 & 0.82 \\
90 & 0.74 & 0.67 & 0.95 & 0.79 \\
95 & 0.66 & 0.60 & 0.98 & 0.75 \\ \hline
\end{tabular}
\end{table}

Euclidean distance measures the straight-line distance between two points in a multi-dimensional space. While it captures the raw distance between features, it poses a challenge due to its potential range of 0 to positive infinity. This unbounded range complicated the process of setting thresholds for classification. To address this, our approach involved calculating the average distance between the features of similar segments to establish a starting point for selecting thresholds. However, this additional processing step added complexity to using Euclidean distance as the metric of choice.\\

Table \ref{tab:cosine_performance} shows the performance metrics obtained when using cosine similarity as the similarity metric for various threshold values.
\begin{table}[h]
\caption{\textbf{Performance Metrics with Cosine Similarity}}
\label{tab:cosine_performance}
\setlength{\tabcolsep}{3pt} 
\renewcommand{\arraystretch}{1.5} 
\centering
\begin{tabular}{|p{40pt}|p{40pt}|p{40pt}|p{40pt}|p{40pt}|}
\hline
\textbf{Threshold} & \textbf{Accuracy} & \textbf{Precision} & \textbf{Recall} & \textbf{F1 Score} \\ \hline
0.15 & 0.80 & 0.75 & 0.92 & 0.83 \\ 
0.20 & 0.82 & 0.81 & 0.86 & 0.83 \\ 
0.25 & 0.83 & 0.87 & 0.80 & 0.83 \\ 
0.30 & 0.82 & 0.91 & 0.74 & 0.80 \\ 
0.35 & 0.79 & 0.93 & 0.65 & 0.76 \\
0.40 & 0.75 & 0.96 & 0.54 & 0.69 \\ 
0.45 & 0.72 & 0.99 & 0.48 & 0.64 \\ 
0.50 & 0.61 & 0.97 & 0.26 & 0.42 \\ \hline
\end{tabular}
\end{table}

Cosine similarity measures the cosine of the angle between two vectors in a multi-dimensional space. The inherent range of cosine similarity (-1 to 1) offers a clear advantage. This bounded range makes it straightforward to establish thresholds for classifying segments as belonging to the same person (genuine) or a different person (imposter) during verification. Specifically, higher cosine similarity values indicate greater similarity, which aligns well with the goal of biometric verification. Moreover, cosine similarity is less sensitive to the magnitude of the vectors, focusing instead on the orientation, which can be beneficial in handling variations in ECG signal amplitude.\par
In our experiments, cosine similarity demonstrated several advantages over Euclidean distance. Firstly, it simplifies the threshold-setting process by providing a bounded range. Secondly, cosine similarity performed slightly better in distinguishing between genuine and imposter segments, as evident from the higher accuracy, precision, and F1 scores achieved at optimal threshold values (e.g., 0.25).
Based on these observations, we selected cosine similarity as our ECG-based authentication system's preferred biometric verification metric.
\subsection{Generalizability of HLSTM models}
 Our evaluation aimed to assess the generalizability of HLSTM models when used for feature extraction in the pipeline for unseen data. The findings, shown in Tables \ref{tab:model_a_performance}, \ref{tab:model_b_evaluation}, and \ref{tab:model_c_performance}, indicate that the model trained on the combined dataset C demonstrated the best generalization performance on the collected dataset. It achieved an accuracy of 86\% and an F1 score of 0.86 at a threshold of 0.3, surpassing the models trained on individual datasets A (accuracy: 83\%, F1 score: 0.83 at 0.31) and B (accuracy: 51\%, F1 score: 0.67 at 0.21) using cosine similarity as the similarity measure. Surprisingly, the model trained on dataset B, which contained extensive recordings from fewer individuals, performed poorly despite having more data per subject.
 This finding suggests that for robust feature extraction, exposure to a greater variety of individuals may be more beneficial than longer recordings on fewer subjects. Model C's superior performance indicates that a larger, more diverse dataset enhances the model's ability to extract generalizable features, even when the number of samples per person is smaller.
These results underscore the critical role of dataset composition in training an ECG-based biometric system.
\begin{table}[h]
\caption{\textbf{Model A Performance on Collected Data}}
\label{tab:model_a_performance}
\setlength{\tabcolsep}{3pt} 
\renewcommand{\arraystretch}{1.5} 
\centering
\begin{tabular}{|p{40pt}|p{40pt}|p{40pt}|p{40pt}|p{40pt}|}
\hline
\textbf{Threshold} & \textbf{Accuracy} & \textbf{Precision} & \textbf{Recall} & \textbf{F1 Score} \\ \hline
0.1  & 0.62 & 0.57 & 1    & 0.72 \\ 
0.13 & 0.65 & 0.59 & 0.99 & 0.74 \\ 
0.15 & 0.68 & 0.61 & 0.98 & 0.75 \\ 
0.18 & 0.71 & 0.64 & 0.97 & 0.77 \\
0.21 & 0.75 & 0.68 & 0.96 & 0.79 \\ 
0.23 & 0.78 & 0.72 & 0.93 & 0.81 \\ 
0.26 & 0.81 & 0.76 & 0.91 & 0.83 \\ 
0.28 & 0.83 & 0.8  & 0.87 & 0.83 \\ 
0.31 & 0.83 & 0.84 & 0.81 & 0.83 \\ 
0.34 & 0.82 & 0.88 & 0.74 & 0.81 \\ 
0.36 & 0.8  & 0.91 & 0.66 & 0.77 \\ 
0.39 & 0.77 & 0.93 & 0.58 & 0.72 \\ 
0.42 & 0.74 & 0.96 & 0.49 & 0.65 \\ 
0.44 & 0.7  & 0.97 & 0.41 & 0.58 \\ 
0.47 & 0.66 & 0.98 & 0.33 & 0.5  \\
0.49 & 0.63 & 0.99 & 0.27 & 0.42 \\ 
0.52 & 0.6  & 1    & 0.21 & 0.34 \\ 
0.55 & 0.58 & 1    & 0.16 & 0.27 \\ 
0.57 & 0.56 & 1    & 0.12 & 0.21 \\
0.6  & 0.54 & 1    & 0.07 & 0.13 \\ \hline
\end{tabular}
\end{table}

\begin{table}[h]
\caption{\textbf{Model B Evaluation on Collected Data}}
\label{tab:model_b_evaluation}
\setlength{\tabcolsep}{3pt} 
\renewcommand{\arraystretch}{1.5} 
\centering
\begin{tabular}{|p{40pt}|p{40pt}|p{40pt}|p{40pt}|p{40pt}|}
\hline
\textbf{Threshold} & \textbf{Accuracy} & \textbf{Precision} & \textbf{Recall} & \textbf{F1 Score} \\ \hline
0.1  & 0.5  & 0.5  & 0.99 & 0.67 \\
0.13 & 0.5  & 0.5  & 0.99 & 0.67 \\
0.15 & 0.51 & 0.5  & 0.99 & 0.67 \\
0.18 & 0.51 & 0.5  & 0.98 & 0.67 \\
0.21 & 0.51 & 0.5  & 0.97 & 0.66 \\
0.23 & 0.5  & 0.5  & 0.95 & 0.66 \\
0.26 & 0.5  & 0.5  & 0.93 & 0.65 \\
0.28 & 0.49 & 0.5  & 0.91 & 0.64 \\
0.31 & 0.49 & 0.5  & 0.88 & 0.63 \\
0.34 & 0.49 & 0.49 & 0.85 & 0.63 \\
0.36 & 0.49 & 0.5  & 0.83 & 0.62 \\
0.39 & 0.5  & 0.5  & 0.79 & 0.61 \\
0.42 & 0.5  & 0.5  & 0.74 & 0.6  \\
0.44 & 0.53 & 0.51 & 0.69 & 0.59 \\
0.47 & 0.53 & 0.52 & 0.63 & 0.58 \\
0.49 & 0.55 & 0.55 & 0.57 & 0.56 \\
0.52 & 0.57 & 0.59 & 0.5  & 0.54 \\
0.57 & 0.59 & 0.64 & 0.43 & 0.51 \\
0.57 & 0.6  & 0.69 & 0.35 & 0.46 \\
0.6  & 0.59 & 0.75 & 0.27 & 0.39 \\ \hline
\end{tabular}
\end{table}

\begin{table}[h]
\caption{\textbf{Model C Performance on Collected Data}}
\label{tab:model_c_performance}
\setlength{\tabcolsep}{3pt} 
\renewcommand{\arraystretch}{1.5} 
\centering
\begin{tabular}{|p{40pt}|p{40pt}|p{40pt}|p{40pt}|p{40pt}|}
\hline
\textbf{Threshold} & \textbf{Accuracy} & \textbf{Precision} & \textbf{Recall} & \textbf{F1 Score} \\ \hline
0.1  & 0.63 & 0.57 & 1    & 0.73 \\
0.13 & 0.66 & 0.6  & 0.99 & 0.75 \\
0.15 & 0.7  & 0.63 & 0.99 & 0.77 \\
0.18 & 0.74 & 0.66 & 0.98 & 0.79 \\
0.21 & 0.77 & 0.7  & 0.96 & 0.81 \\
0.23 & 0.8  & 0.74 & 0.95 & 0.83 \\
0.26 & 0.83 & 0.77 & 0.93 & 0.84 \\
0.28 & 0.85 & 0.81 & 0.9  & 0.85 \\
0.31 & 0.86 & 0.85 & 0.87 & 0.86 \\
0.34 & 0.86 & 0.88 & 0.83 & 0.85 \\
0.36 & 0.85 & 0.91 & 0.77 & 0.84 \\
0.39 & 0.83 & 0.93 & 0.72 & 0.81 \\
0.42 & 0.81 & 0.95 & 0.64 & 0.77 \\
0.44 & 0.78 & 0.97 & 0.57 & 0.72 \\
0.47 & 0.74 & 0.98 & 0.5  & 0.66 \\
0.49 & 0.71 & 0.98 & 0.42 & 0.59 \\
0.52 & 0.67 & 0.99 & 0.35 & 0.51 \\
0.55 & 0.64 & 0.99 & 0.28 & 0.44 \\
0.57 & 0.61 & 1    & 0.22 & 0.35 \\
0.6  & 0.57 & 0.99 & 0.15 & 0.26 \\ \hline
\end{tabular}
\end{table}

\subsection{Experiments on Enrolment Time}
\begin{figure}[h]
    \centering
    \includegraphics[width=1.0\linewidth]{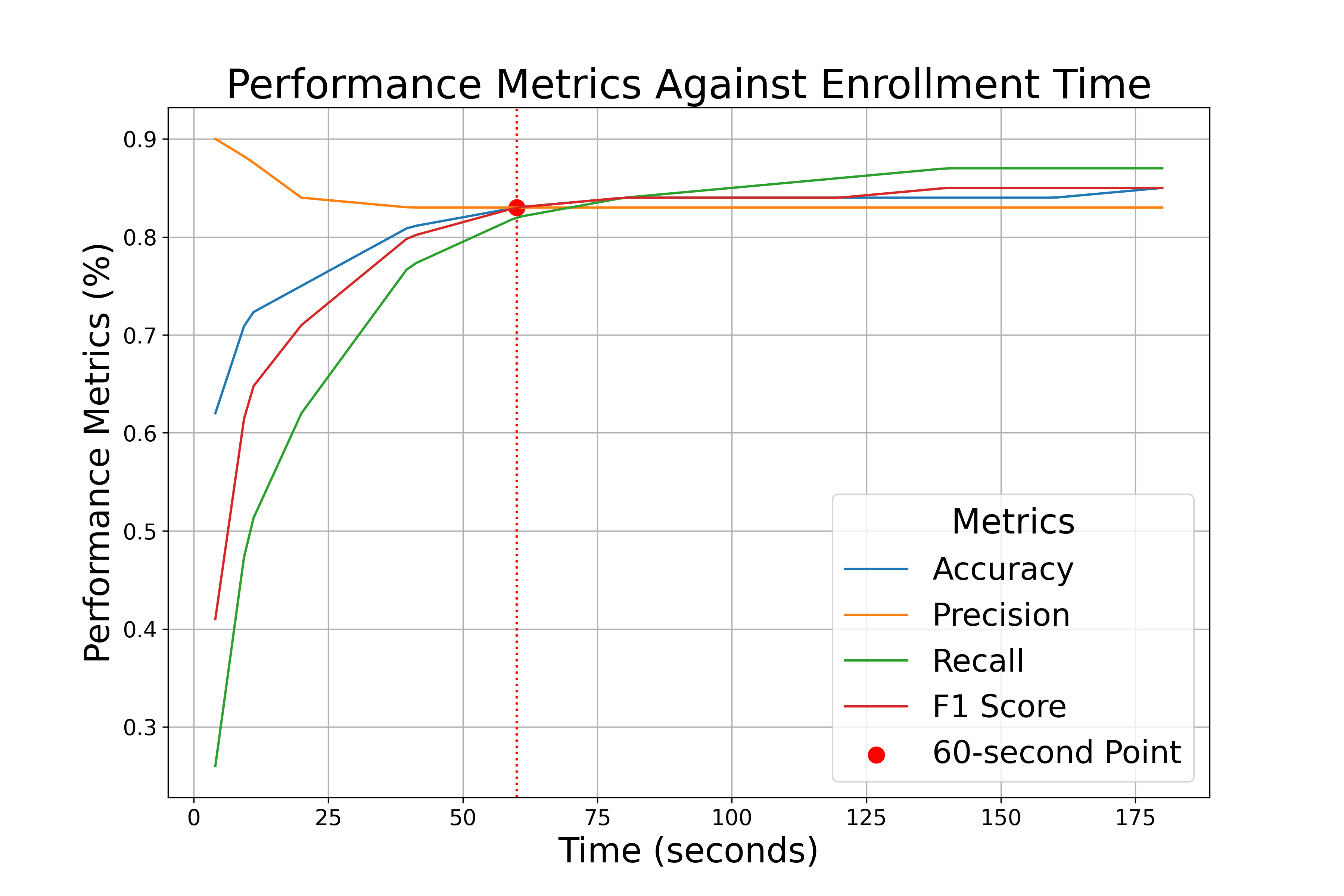}
    \caption{Performance metrics for different enrolment times. The metrics reach a plateau after approximately 1 minute, indicating that this duration captures enough biometric information for accurate verification.}
    \label{fig:performance_metrics}
\end{figure}

A crucial aspect of our ECG-based biometric recognition system is the duration of the enrolment phase, during which the user's biometric template is generated. Our analysis revealed a trade-off between very short enrolment times and excessively long ones, as shown in Table \ref{tab:erolment}. At the lower end, very short enrolment times seemed insufficient to capture enough ECG signal characteristics and variations, resulting in biometric templates that could not reliably authenticate future segments. However, extending the enrolment period beyond a certain point yielded no significant performance gains.
\begin{table}[h]
\caption{\textbf{Performance Metrics for Different Enrolment Time}}
\label{tab:erolment}
\setlength{\tabcolsep}{3pt} 
\renewcommand{\arraystretch}{1.5} 
\centering
\begin{tabular}{|p{40pt}|p{40pt}|p{40pt}|p{30pt}|p{30pt}|p{30pt}|}
\hline
\textbf{Time (seconds)} & \textbf{Threshold} & \textbf{Accuracy} & \textbf{Precision} & \textbf{Recall} & \textbf{F1 Score} \\ \hline
4   & 0.31 & 0.62 & 0.90 & 0.26 & 0.41 \\
10  & 0.31 & 0.72 & 0.88 & 0.50 & 0.64 \\
20  & 0.31 & 0.75 & 0.84 & 0.62 & 0.71 \\
40  & 0.31 & 0.81 & 0.83 & 0.77 & 0.80 \\
60  & 0.31 & 0.83 & 0.83 & 0.82 & 0.83 \\
80  & 0.31 & 0.84 & 0.83 & 0.84 & 0.84 \\
100 & 0.31 & 0.84 & 0.83 & 0.85 & 0.84 \\
120 & 0.31 & 0.84 & 0.83 & 0.86 & 0.84 \\
140 & 0.31 & 0.84 & 0.83 & 0.87 & 0.85 \\
160 & 0.31 & 0.84 & 0.83 & 0.87 & 0.85 \\
180 & 0.31 & 0.85 & 0.83 & 0.87 & 0.85 \\ \hline
\end{tabular}
\end{table}
A one-minute enrolment time emerged as the optimal duration, striking a balance between capturing sufficient biometric information and maintaining user convenience. As seen in Figure \ref{fig:performance_metrics}, the performance metrics reached a plateau at this duration. This is likely due to redundancy in the additional data collected beyond this period. Once the system has gathered a comprehensive set of ECG features, additional data minimally improves the model's accuracy.

\subsection{Biometric Performance on a Single Segment}
\begin{figure}[h]
    \centering
    \includegraphics[width=1.0\linewidth]{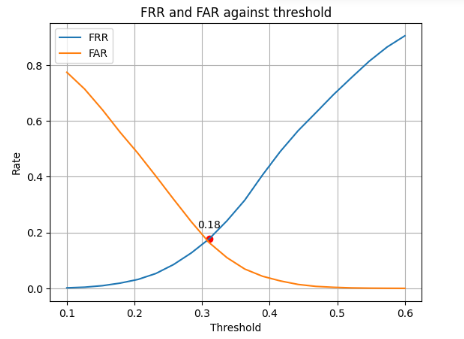}
    \caption{This plot depicts the FRR and FAR of the verification system for varying cosine similarity thresholds. The intersection of the curves at the threshold of 0.31 indicates a point when both FRR and FAR have been minimized, for a value of 0.18}
    \label{fig:Biometric results}
\end{figure}

To assess the biometric performance of the verification while using a single ECG segment, we varied the thresholds for the cosine similarity metric, which was used for verification. We observed the changes in FRR and FAR as shown in Figure \ref{fig:Biometric results}.

This analysis yielded an FRR and FAR of 0.18 for the optimal threshold of 0.31. While this might seem acceptable at first glance, it translates to rejecting 18 out of 100 genuine users and accepting 18 out of 100 imposters. These error rates would be problematic for real-world deployment scenarios.

\section{Discussion} \label{discussions}

\subsection{Confidence System for Improved Biometric Performance}
A confidence system approach was used to enhance the reliability and accuracy of the biometric system. This system ensures user verification is not based on a single segment but on multiple segments, thereby increasing robustness and accuracy.

The confidence system works as follows:

\begin{enumerate}
    \item Segmentation: The ECG signal is divided into multiple segments using a constant window.
    \item Individual Segment Verification:
    \begin{enumerate}
        \item Each segment undergoes preprocessing as described in the methodology section.
        \item The normalized segment is passed through the LSTM model, which outputs a context vector that is compared with the template to produce a similarity score.
    \end{enumerate}
    \item Aggregation of Verification Scores:
    \begin{enumerate}
        \item Verification scores from multiple segments are aggregated to compute a confidence score by counting how many segments lie above the set cosine similarity threshold.
    \end{enumerate}
    \item Threshold and Decision Making:
    \begin{enumerate}
        \item The aggregated confidence score is compared against a predefined threshold.
        \item The user is verified if the confidence score exceeds the threshold. Otherwise, the user is not verified.
    \end{enumerate}
\end{enumerate}

The confidence system ensures that occasional noisy segments or outliers do not adversely impact the verification outcome, thus improving the overall performance of the biometric system. For simplicity, the window size used for segmenting the ECG signal during verification was half the duration used during enrolment.

Due to this confidence system, we opted to work with a slightly lower cosine similarity threshold for individual segment verification. This strategy aimed to reduce the FRR, meaning fewer genuine user segments are rejected, as would be the effect from Figure \ref{fig:Biometric results}. Since imposters must be successfully verified across multiple segments, the confidence system will still minimize the impact of a slightly increased FAR.

\subsection{Mobile Application Development}

The ECG Biometrics App was developed using Flutter to be compatible with Android devices and communicate with the OXA device via Bluetooth.

\textbf{System Architecture}
\begin{figure*}[htbp]
    \centering
    \includegraphics[width=\textwidth]{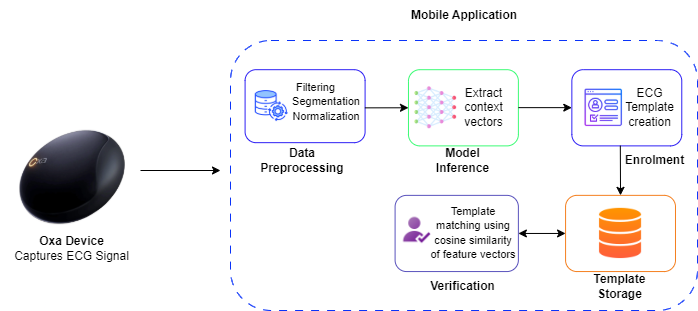}
    \caption{ECG Biometric Application System Architecture}
    \label{fig:architecture}
\end{figure*}

The app follows this workflow:
\begin{enumerate}
    \item The user launches the application.
    \item The application connects to the OXA device via Bluetooth to acquire ECG signals.
    \item The system checks for an existing biometric template (iECG).
    \begin{enumerate}
        \item If no template exists, the user must create an account and enrol their ECG biometric data through the enrolment process.
        \item If a template exists, the user completes the verification process.
    \end{enumerate}
\end{enumerate}

\paragraph{Enrolment Process}
\begin{enumerate}
    \item The user initiates the enrolment process.
    \item The app captures ECG data from the OXA device for 1 minute.
    \item The data is processed to create an ECG template, which is stored on the device.
\end{enumerate}

\paragraph{Verification Process}
\begin{enumerate}
    \item The user initiates the verification process.
    \item The app captures ECG data from the OXA device for 30 seconds.
    \item The data is processed and compared with the stored ECG template.
    \item If the confidence score meets the threshold, the user is granted access to the home screen.
\end{enumerate}

\paragraph{Profile Screen}
After successful enrolment or verification, the user is redirected to their profile screen.

\begin{figure}[h]
  \centering
  \includegraphics[width=0.5\textwidth]{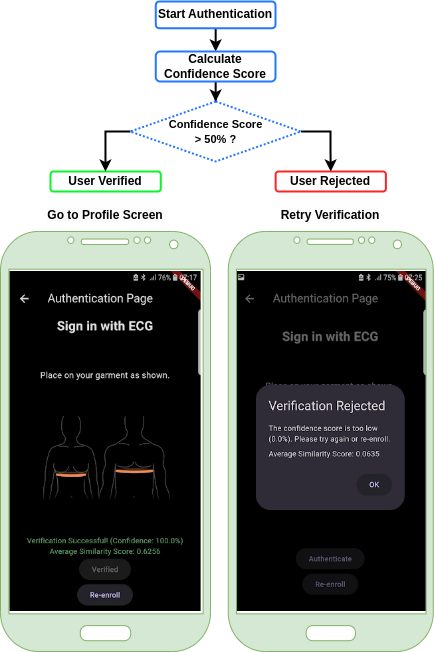}
  \caption{Flow Diagram Showing Successful Authentication and Rejection}
  \label{fig:authentication_flow}
\end{figure}

\subsection{Model Conversion}

To deploy our model, a custom layer that performs our preprocessing was added before the input layer. Both TFLite and ONNX conversions were performed and compared against each other and the original model in terms of accuracy on the test set, inference time, and model size. 

Table \ref{tab:model_conversion_results} shows the conversion results for the different conversion formats. Notably, the ONNX format had the fastest inference speed compared to the other formats. This, coupled with its smaller size, made it well suited for deployment on a mobile phone.
\begin{table}[h]
\caption{\textbf{Model Conversion Results}}
\label{tab:model_conversion_results}
\setlength{\tabcolsep}{3pt} 
\renewcommand{\arraystretch}{1.5} 
\centering
\begin{tabular}{|p{40pt}|p{40pt}|p{40pt}|p{40pt}|}
\hline
\textbf{Model} & \textbf{Model Size (KB)} & \textbf{Model Accuracy} & \textbf{Inference Time per Step (sec)} \\ \hline
Original Model & 2003  & 99.2\%  & 0.19366 \\ 
\textbf{ONNX Model} & \textbf{669} & \textbf{93.54\%} & \textbf{0.00404} \\ 
TFLite Model & 679   & 93.54\%  & 0.01987 \\ \hline
\end{tabular}
\end{table}


\subsection{Results on Real World Testing}
To evaluate the performance and robustness of the ECG biometric authentication system, comprehensive testing was conducted with both a genuine enrolled user and imposters. Cosine similarity and confidence thresholds were set at 0.25 and 50\%, respectively.
\subsubsection{Testing with Genuine User Enrolled}
A single individual participated in testing by performing three authentication tests daily (morning, afternoon, and evening) over 8 days, resulting in 24 total tests. During each test, the user wore the ECG belt and Oxa device, initiating the verification process through the mobile application, which captured and processed real-time ECG data. This data was compared with the user's stored biometric template using the confidence system approach. The resulting confidence scores and average cosine similarity scores were documented. Out of the 24 tests, there was a single failed instance where the user was denied access with a confidence level of 40.9\% and an average cosine similarity score of 0.2418, both of which were just below our set thresholds. The False Rejection Rate (FRR) was calculated as 4.167\%, indicating that approximately 4 out of 100 genuine authentication attempts will be rejected.
\subsubsection{Imposter Testing}
A group of 15 individuals not enrolled in the system participated in imposter testing. Each imposter wore the ECG belt and Oxa device and initiated the verification process through the mobile application, and the app captured and processed their real-time ECG data. Using the confidence system approach, this data was compared with the genuine user's stored biometric template. The resulting confidence scores and average cosine similarity scores were documented. Out of the 15 tests, there was a single successful impersonation where one person gained access with a confidence level of 68.2\% (see Table \ref{tab:imposter_tests}). The False Acceptance Rate (FAR) was calculated as 6.667\%, indicating that approximately 7 out of 100 imposters will gain access.

\begin{table}[h]
\caption{\textbf{Imposter Tests}}
\label{tab:imposter_tests}
\setlength{\tabcolsep}{3pt} 
\renewcommand{\arraystretch}{1.5}  
\centering
\begin{tabular}{|p{40pt}|p{40pt}|p{40pt}|p{40pt}|}
\hline
\textbf{Test Number} & \textbf{Average Similarity Score} & \textbf{Confidence Score (\%)} & \textbf{Verification Status} \\ \hline
1  & 0.0635  & 0    & Failed      \\
2  & 0.0800  & 0    & Failed      \\
3  & -0.0101 & 0    & Failed      \\
4  & 0.0736  & 0    & Failed      \\
5  & 0.1166  & 0    & Failed      \\
6  & 0.0609  & 0    & Failed      \\
7  & 0.0287  & 0    & Failed      \\
8  & -0.0006 & 0    & Failed      \\
9  & 0.0434  & 0    & Failed      \\
\textbf{10} & \textbf{0.2746} & \textbf{68.2} & \textbf{Successful} \\
11 & 0.1580  & 4.5  & Failed      \\
12 & 0.1267  & 0    & Failed      \\
13 & 0.0742  & 0    & Failed      \\
14 & 0.1125  & 0    & Failed      \\
15 & 0.2211  & 36.4 & Failed      \\ \hline
\end{tabular}
\end{table}

\begin{figure*}[htbp]
  \centering
  \subfloat[]{\includegraphics[width=0.4\textwidth]{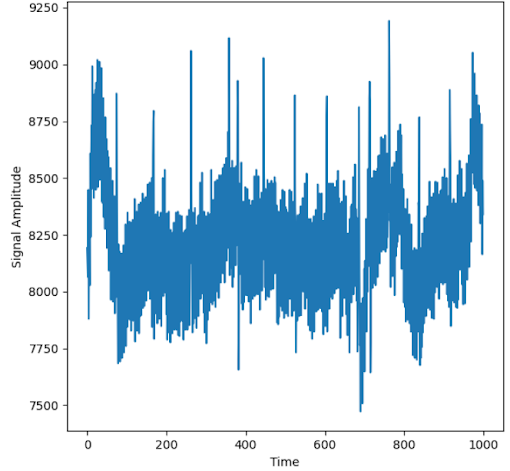}%
  \label{fig_noisy_1}}
  \hfil
  \subfloat[]{\includegraphics[width=0.4\textwidth]{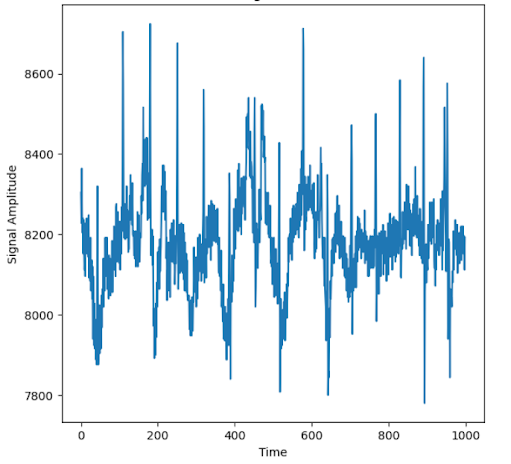}%
  \label{fig_noisy_2}} \\
  \subfloat[]{\includegraphics[width=0.4\textwidth]{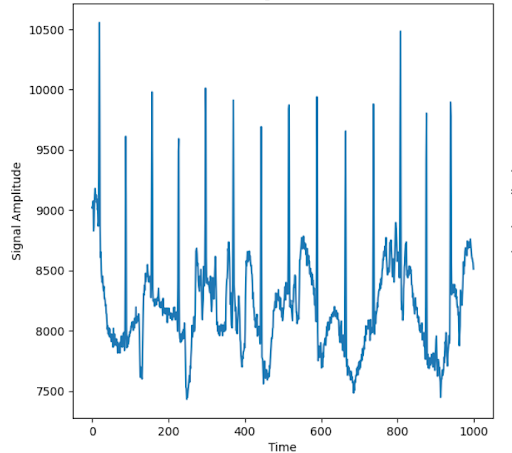}%
  \label{fig_noisy_3}}
  \hfil
  \subfloat[]{\includegraphics[width=0.4\textwidth]{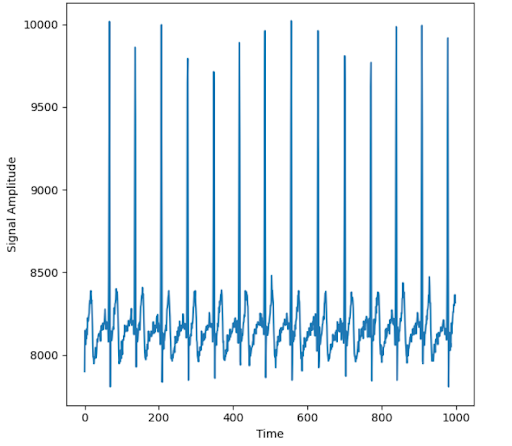}%
  \label{fig_best_ecg}}
  \caption{Top row: ECG signals of individuals with the most false negatives. Bottom row: ECG of an individual with few false negatives.}
  \label{fig_combined_ecgs}
\end{figure*}

Incorporating a confidence system into our ECG-based biometric recognition model significantly enhanced the reliability and accuracy of the authentication process, which had a profound effect on reducing both the FRR and FAR:

\begin{enumerate}
    \item \textbf{False Rejection Rate (FRR):} The rate dropped from 18\% to 4.167\% (1 in 24). This improvement means the system is significantly less likely to reject genuine users, enhancing the overall user experience.
    \item \textbf{False Acceptance Rate (FAR):} The rate decreased from 18\% to 6.667\% (1 in 15). This reduction demonstrates a substantial improvement in the system's ability to identify and reject imposters accurately.
\end{enumerate}

\subsection{Impact of Noisy ECG on Verification Performance}

While evaluating our best-performing model, trained on dataset C, we observed a pattern in the distribution of false negatives (incorrect rejections), i.e., a significant portion of these false negatives originated from a small subset of individuals. Notably, analysis of their ECG recordings, shown in Figure \ref{fig_combined_ecgs}, revealed a high degree of noise, even after filtering.  These noisy recordings could be attributed to two main factors: improper placement of the ECG wearable during data collection or motion artifacts introduced by the user's movements.
This finding underscores the model's sensitivity to the quality of the input ECG data.  Noisy ECG signals can introduce inconsistencies that hinder the model's ability to accurately extract features and perform reliable comparisons during genuine user verification.

\section{Conclusion} \label{conclusion}
This study highlights the potential of wearable ECG-based biometric authentication and provides some critical insights based on experimental results.
First, the choice of a threshold for cosine similarity is critical. The best performance was achieved at a threshold of 0.31, with an accuracy of 86\%, a precision of 85\%, a recall of 87\%, and an F1 score of 86\%. This proves that threshold optimization greatly influences the accuracy and reliability of the system.
Another critical parameter is the enrolment time. In this case, we identified an optimal period of 60 seconds. As the enrolment time increased, very marginal changes were observed beyond 60 seconds. The 60-second enrolment time balances user experience and produces the best results, with an accuracy of 85\%, precision of 83\%, recall of 87\%, and an F1 score of 85\%.
The model's conversion to ONNX format significantly reduced the inference time, making it deployable on low-resource devices. We observed a slight loss in accuracy, from 99.2\% to 93.54\%, but this is acceptable for most practical applications.
The system's real-world testing revealed a false rejection rate of 4.17\% and a false acceptance rate of 6.67\%. This means it can correctly identify a valid user with a relatively low rate of unauthorized access. 
Model C, trained on the merged datasets A and B and therefore on more users, had the overall best performance. This highlights the advantage of using a larger dataset for training, enhancing the model's ability to generalize better.

\section*{Acknowledgment}
The authors thank Nanoleq AG, Zurich, Switzerland, for granting them access to the anonymized in-house database used in this study.

\bibliographystyle{IEEEtran}
\bibliography{references}

\begin{IEEEbiography}[{\includegraphics[width=1in,height=1.25in,clip,keepaspectratio]{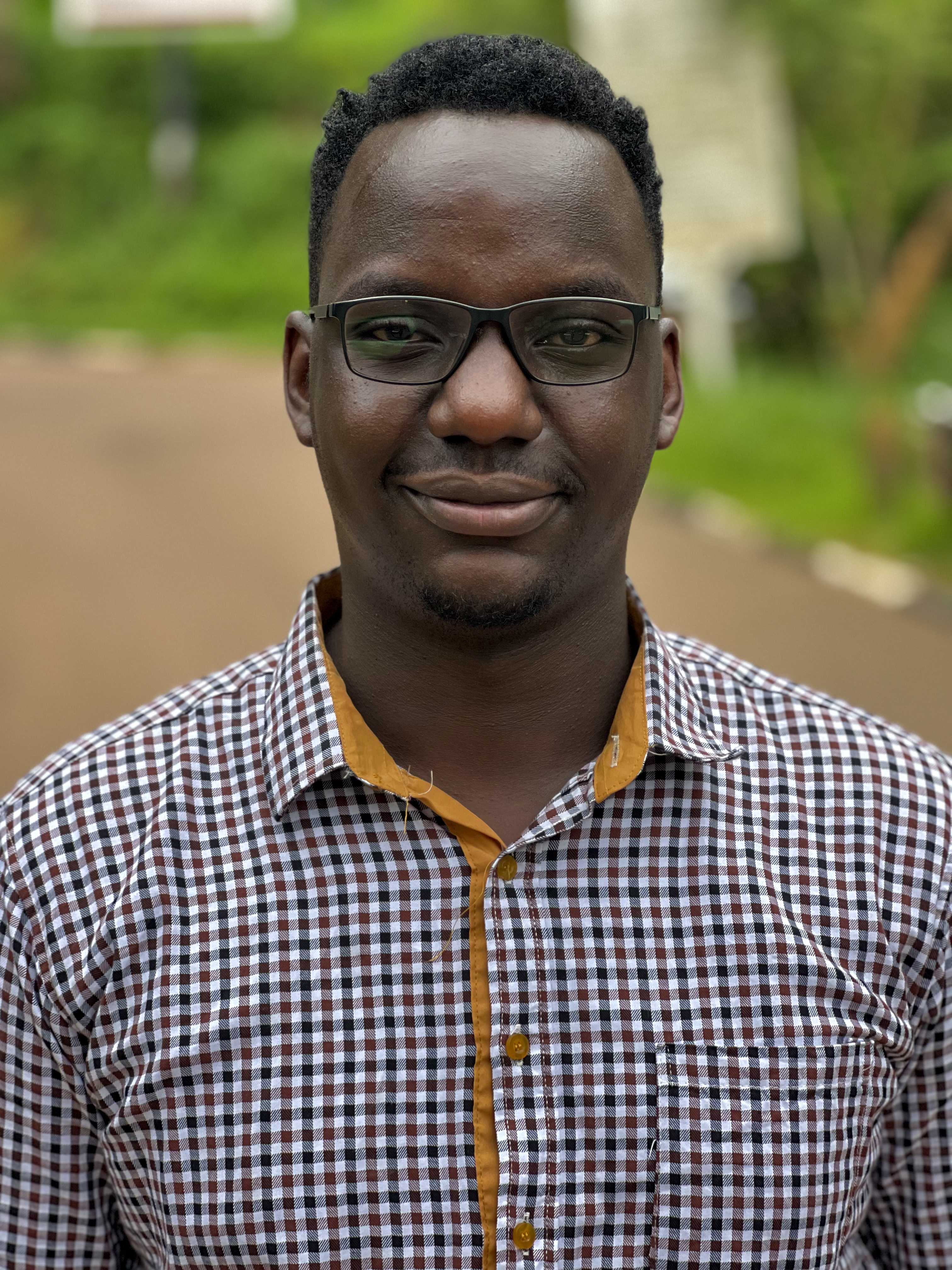}}]{Peter Paul Oketta} 
is currently a Machine Learning Engineer at the Marconi Research and Innovations Laboratory, Makerere University in Kampala, Uganda. His work focuses on developing and deploying AI solutions for healthcare and agriculture. He holds a Bachelor of Science in Electrical Engineering from Makerere University. His research interests include AI applications in healthcare, signal processing, and design optimization.
\end{IEEEbiography}

\begin{IEEEbiography}[{\includegraphics[width=1in,height=1.25in,clip,keepaspectratio]{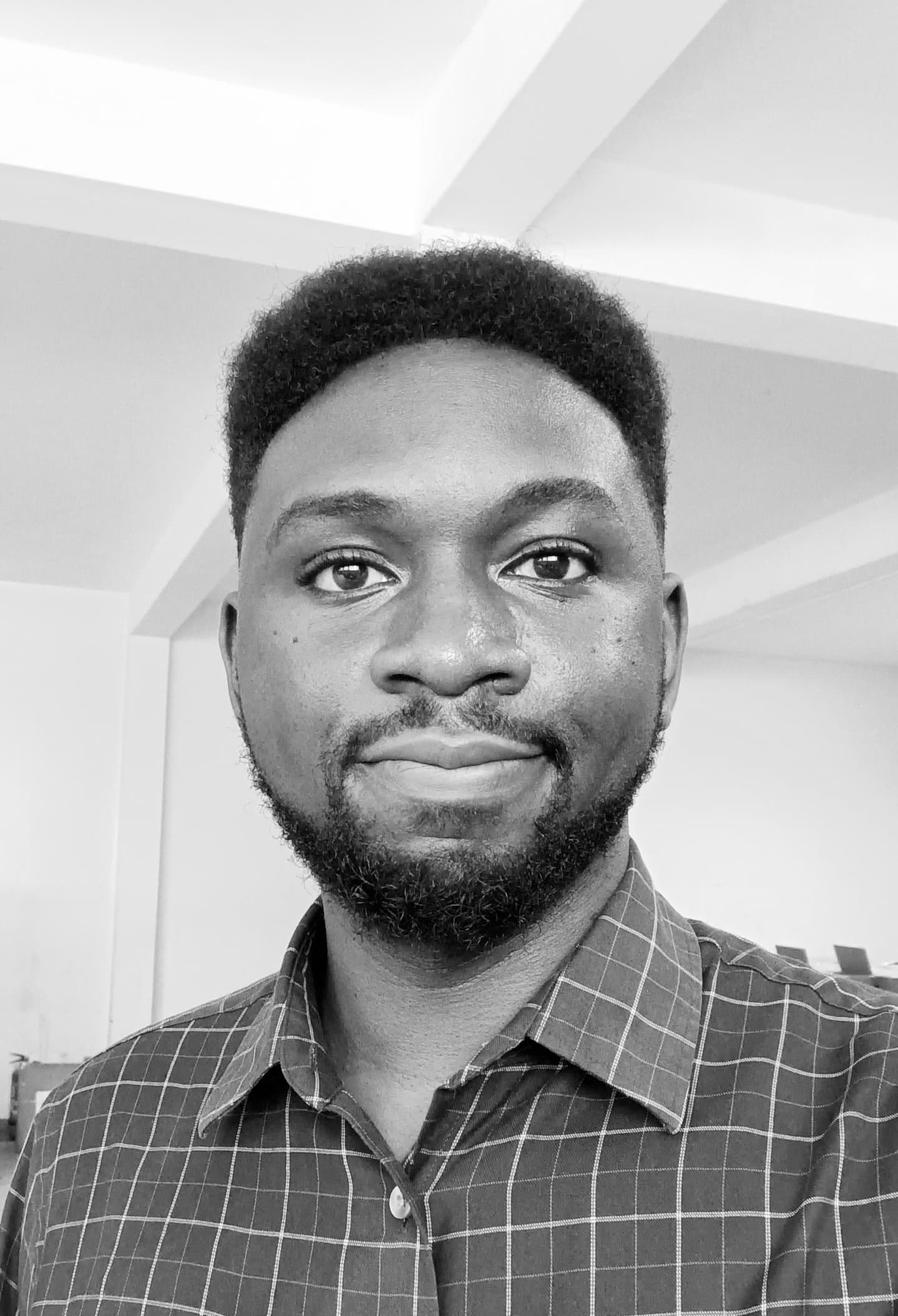}}]{Michael Ssengendo} 
received the B.Sc. degree in Electrical Engineering from Makerere University, Kampala, Uganda, in 2025. He is currently a research engineer at the Marconi AI Lab. His research interests include embedded systems, computer vision, reinforcement learning, and Internet of Things (IoT) solutions, focusing on biometric systems and AI for good applications.
\end{IEEEbiography}

\begin{IEEEbiography}[{\includegraphics[width=1in,height=1.25in,clip,keepaspectratio]{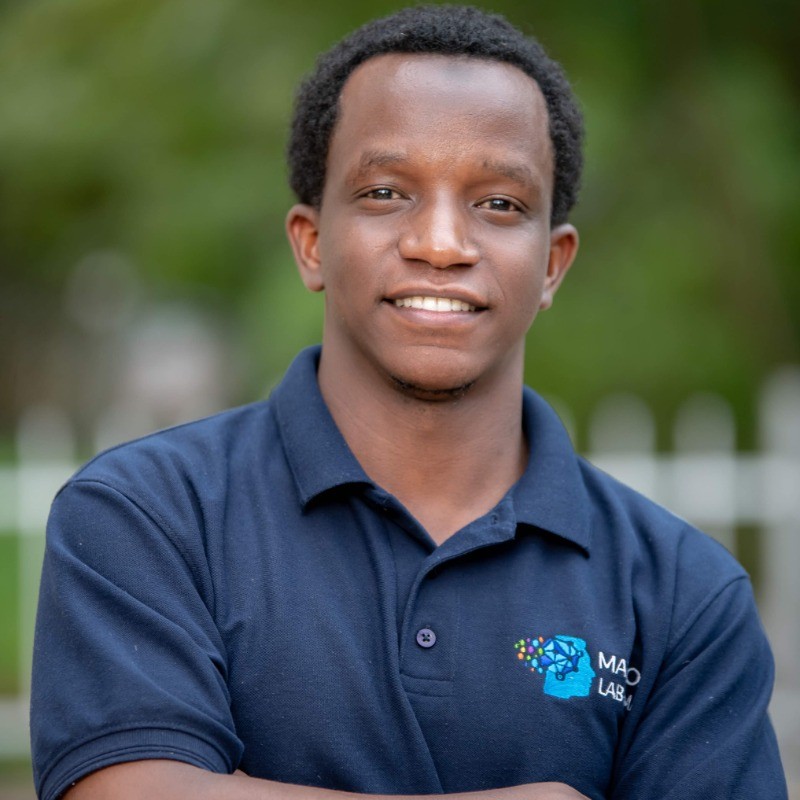}}]{Sudi Murindanyi} 
is a Computer Scientist with expertise in machine learning, deep learning, and computer vision. He holds a BSc in Computer Engineering from Makerere University and an MSc in Computer Science, awarded under the Google DeepMind Scholarship. His research is currently focused on advanced 3D and video data analysis and modelling, multimodal models for medical and agricultural data, and edge deployment of machine learning models for real-time field applications. He currently serves as a Teaching Assistant at Makerere University and a Research Scientist at Marconi Lab.
\end{IEEEbiography}

\begin{IEEEbiography}[{\includegraphics[width=1in,height=1.25in,clip,keepaspectratio]{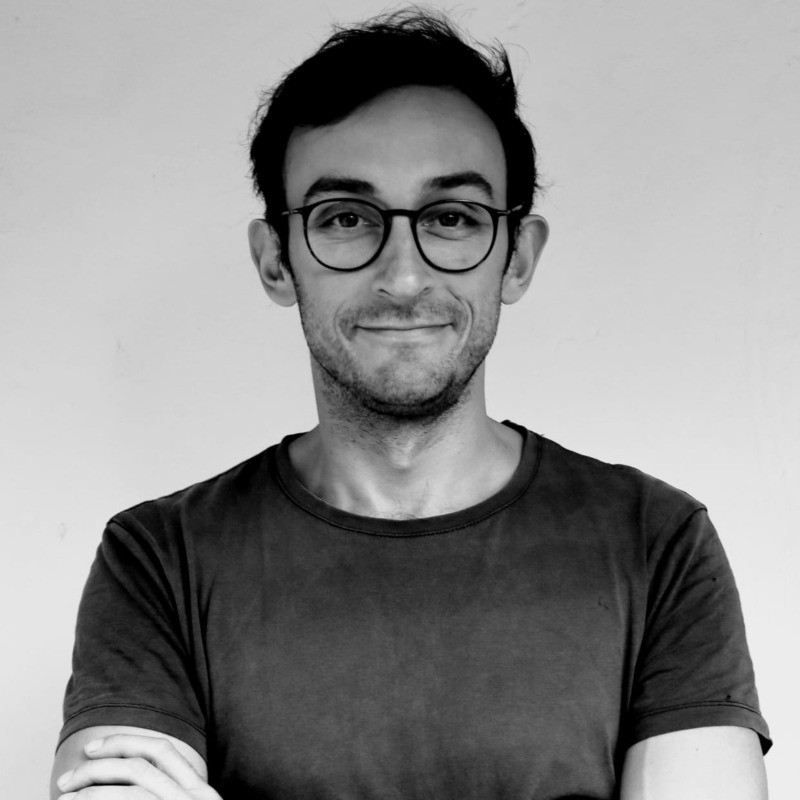}}]{Jan Mikelson} 
 is Head of Data Science at Nanoleq, focusing on signal processing and data science. He is also a Visiting Researcher at The Marconi Research and Innovations Laboratory, developing AI solutions for energy systems, healthcare, and agriculture in Uganda. With a PhD in Computational Systems Biology from ETH Zurich and prior roles as a Senior Scientist in Biostatistics at MSD and Postdoctoral Researcher at ETH, his expertise spans stochastic modeling, Bayesian inference, and machine learning. He has extensive academic and industry experience in statistics and research.
\end{IEEEbiography}

\begin{IEEEbiography}[{\includegraphics[width=1in,height=1.25in,clip,keepaspectratio]{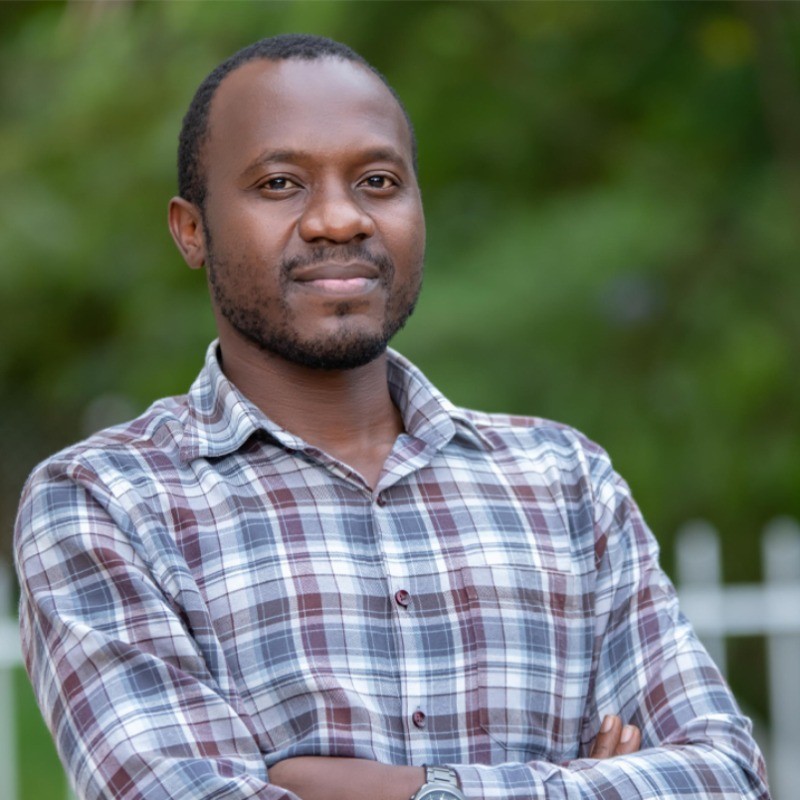}}]{Andrew Katumba} 
is a Senior Lecturer and Researcher at Makerere University and the Lead at The Marconi Research and Innovations Laboratory. With a PhD in Photonics Engineering from Ghent University, his expertise spans neuromorphic computing, nanophotonics, and machine learning. He has held roles as a Postdoctoral Researcher at Ghent University, a Visiting Fellow at Oxford, and a Research Assistant at Fraunhofer IOSB. With over a decade of experience, he has contributed to teaching, software development, and advanced research in photonics and telecommunications.
\end{IEEEbiography}

\end{document}